\documentclass[twocolumn, linenumbers]{aa} 

\usepackage[multiple]{footmisc}
\usepackage[hidelinks]{hyperref}
\usepackage{graphicx}
\usepackage{float}
\usepackage{multirow}
\usepackage{subcaption} 
\usepackage{lscape}
\usepackage{txfonts}
\usepackage{xcolor}
\usepackage{placeins}

\begin{document}
\title{Transition Region Composition During Active Region Birth}

\author{
T. Varesano\inst{1,2}  
\and
N. Zambrana Prado\inst{3}  
\and
D. M. Hassler\inst{1}
\and
P. R. Young\inst{4,5} 
\and
J. Plowman\inst{1}  
\and
D. Baker\inst{3}  
\and
J. M. Laming\inst{6} 
\and
D. J. Knipp\inst{2} 
\and
M. Molnar\inst{1} 
\and
A. Shrivastav\inst{1} 
}

\institute{
Southwest Research Institute, Boulder, CO, USA
\and 
University of Colorado Boulder, Smead Aerospace Engineering Sciences Department
\and
University College London, Mullard Space Science Laboratory, Holmbury St. Mary, Dorking, Surrey, RH5 6NT, UK
\and 
NASA Goddard Space Flight Center, Heliophysics Division,
Greenbelt, MD 20771, USA
\and
Department of Mathematics, Physics and Electrical Engineering, Northumbria University, Newcastle upon Tyne, NE1 8ST, UK
\and
Space Science Division, Naval Research Laboratory, Code 7918, Washington, DC 20375, USA 
}

\date{Received December 2026; accepted XXX}

\abstract{

Plasma in the solar corona often exhibits an abundance enhancement of low-first ionization potential (FIP) elements, yet how this is established during the earliest stages of magnetic flux emergence remains poorly constrained observationally. Capturing the birth of an active region with extreme-ultraviolet spectroscopy is particularly rare, especially in an isolated quiet-Sun environment. 

Here, we present a spectroscopic time series of the elemental composition of active region NOAA 13187, observed from within hours of its emergence by synoptic observations from the Spectral Imaging of the Coronal Environment (SPICE) on board Solar Orbiter between 2023 January 9 and 11. Combining SPICE Mg IX/Ne VIII and S V/O IV abundance diagnostics with SDO/AIA differential emission measures and SDO/HMI magnetograms, we investigate the development of elemental fractionation alongside the evolution of the magnetic field and coronal loop system. 

The Mg/Ne relative FIP bias initially exhibits a quiet-Sun range value of $\sim$1.9 before increasing at an average rate of $\sim$0.08 h$^{-1}$ over the observing period, reaching a value of $\sim$5 within two days of emergence. In contrast, the S/O relative FIP bias remains close to unity throughout the observed evolution. This distinct behavior is consistent with ponderomotive fractionation driven by resonant Alfvén waves in closed magnetic loops, where fractionation occurs predominantly in the upper chromosphere. The evolving magnetic geometry may modify the conditions for wave resonance, while persistent Doppler velocities of opposite signs, of the order of $\sim$5 km s$^{-1}$ at the magnetic footpoints suggest that flows may contribute to the redistribution of fractionated plasma. The delayed increase in the Mg/Ne FIP bias further suggests a coronal origin for the Alfvén waves responsible for elemental fractionation. These observations provide rare observational constraints on the timescales and physical conditions governing the establishment of elemental fractionation during active region birth.}



\maketitle
\section{Introduction}
Elemental composition provides an important diagnostic of the physical processes operating in the solar atmosphere and of the mechanisms that govern the transport of plasma into the corona. In particular, the relative enhancement of elements with low first ionization potential (FIP) compared with high-FIP elements (the FIP effect, \cite{meyer_1985}) is a well-established characteristic of coronal plasma and the solar wind. The magnitude of this fractionation, commonly expressed through a FIP bias, varies between different magnetic environments and can provide information about the origin, confinement, and evolution of coronal plasma \citep{laming_fip_2015, laming_first_2017, 2015Brooks}.

Small-scale magnetic structures such as coronal bright points (CBPs) and emerging flux regions (EFRs) offer a valuable opportunity to investigate the development of elemental fractionation on relatively short spatial and temporal scales \citep{fleck_mgne_1997, baker_coronal_2018}. 
In particular, structures emerging in quiet Sun (QS) regions provide an opportunity to follow the evolution of plasma composition in a relatively isolated magnetic environment, where contributions from pre-existing active-region loops and previously fractionated coronal plasma are less prominent.
Because the plasma contained within an emerging structure may initially retain a composition close to that of the photosphere, tracking its subsequent evolution can provide constraints on how rapidly abundance fractionation develops as plasma is heated and transported into the upper atmosphere.
However, capturing the earliest stages of magnetic flux emergence with spectroscopic observations remains challenging, and following their compositional evolution is even more complex. Their limited spatial extent and unpredictable emergence, combined with the restricted field of view and temporal coverage of many spectroscopic instruments, make observations that follow their compositional evolution from emergence relatively rare.

The Spectral Imaging of the Coronal Environment (SPICE, \citealt{2020SPICE}) instrument on board Solar Orbiter \citep{Muller2020} provides simultaneous spectroscopic measurements of several low- and high-FIP elements formed over a broad range of temperatures, covering the chromosphere to the low corona. These capabilities make SPICE particularly well suited for investigating the compositional evolution of small-scale, dynamic coronal structures. Its synoptic observations are especially valuable because observational studies of CBPs and developing active regions (ARs) composition in the extreme ultraviolet (EUV) remain remarkably limited \citep{Madjarska2019}, especially in the lower atmosphere. In one of the few dedicated studies, \cite{2008Brosius} observed a newly emerged CBP with a sounding-rocket spectrometer and found abundances consistent with photospheric composition. However, the short duration of the observation provided only a snapshot of the compositional state, leaving its temporal evolution unconstrained.\\

In this study, we use SPICE and Solar Dynamics Observatory (SDO, \citealt{2012SDO}) observations to examine the temporal and spatial evolution of the Mg/Ne and S/O relative abundances within an emerging active region. This work builds on \citet{Varesano2026}, who followed the FIP bias of an active region during its late emergence phase. Here we go a step further: NOAA 13187 is observed from its birth, within hours of the first appearance of its magnetic field, and in an isolated quiet-Sun environment. Such a clean setting minimizes the contribution of pre-existing loops and previously fractionated plasma, allowing us to study the fractionation and transport mechanisms with as little contamination as possible. We investigate how the Mg/Ne and S/O ratios change as the magnetic structure develops and compare the behavior of the two diagnostics across different regions of NOAA 13187. Our aim is to determine whether measurable compositional changes occur during the earliest evolution of the structure and to assess what these observations can reveal about the timescales and physical conditions associated with elemental fractionation in the low solar atmosphere.

\section{Evolution of the active region} \label{sec:data}
To provide additional details to the SPICE observations, we use data at a higher cadence from the SDO/HMI \citep{2012HMI} instrument, as well as from SDO/AIA \citep{2012AIA}. The two spacecraft had a longitudinal separation of 28.3 degrees, and Solar Orbiter was at 0.95 AU at the time of observations. The AR evolution from HMI, AIA and SPICE is depicted in Figures \ref{fig:AIA} and \ref{fig:SPICE}, respectively. 
\subsection{Coronal Evolution}

The AR this study focuses on appeared on the Sun in a very quiet, isolated region on January 9, 2023. The brightening appears in the AIA 171 \AA\, channel at around 14:00 UTC. In addition to Figure \ref{fig:AIA}, the flux emergence is shown in supplementary Movies 1 and 2, showing the EUV and magnetograms, respectively. The region of interest is indicated by a red cross. The small active region arises in an isolated area dominated by the quiet Sun, allowing the dipole to form and evolve relatively undisturbed for the duration of our study. After 16:00 UTC on January 11th, NOAA 13187 starts heavily interacting with NOAA 13185, and therefore stops being in its isolated phase.

There have been no flares reported throughout the observing period (2023 January 9--11) for NOAA AR 13187 \footnote{\url{https://vsolar.mssl.ucl.ac.uk/helio-vo/solar_activity/arstats/arstats_page5.php?region=13187}} \footnote{\url{https://www.solarmonitor.org/}}, and no major changes are seen in the AIA 94 \AA\;and 131 \AA\;passbands. The absence of flaring activity is important for our analysis: flares can drive rapid, localized heating that temporarily modifies the observed plasma composition and the ionization state of the emitting plasma, and can therefore complicate the interpretation of line ratios such as Mg/Ne and S/O. Because the region evolves in a quasi-steady manner, the compositional changes we measure can be more confidently attributed to the gradual emergence and aging of the active region, rather than to transient energy release.

The AIA 171 band allows the evolution of the coronal loop system to be seen at higher spatial and temporal resolution than possible with SPICE. In Figure \ref{fig:AIA}, the AR shows relatively compact and faint coronal emission compared to its surroundings. As the region evolves, small loops start to emerge followed by larger structures and fan loops. Starting January 10, the loops occupy a much larger area and seem to connect the region to the surrounding corona, suggesting active magnetic restructuring over the course of a few days. In the SPICE observations (Figure \ref{fig:SPICE}), the conclusions made with AIA are further confirmed. What emerges as a bright point develops loop-like structures as the frames evolve, with a clear distinction between a bright core and fainter loops surrounding it.

\subsection{Flux emergence and dipole evolution}
\begin{figure*}
    \centering
    \includegraphics[width=\linewidth]{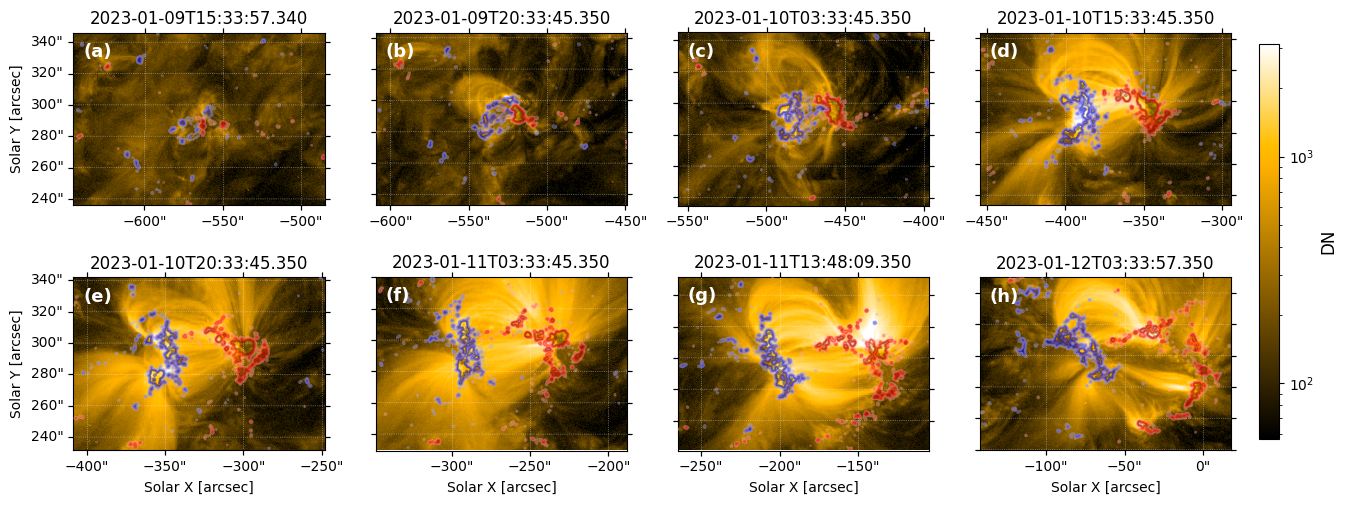}
    \caption{Active region NOAA 13187 tracked in SDO/AIA 171 \AA\,channel cutouts, dominated by Fe IX emission and tracing plasma from 0.6 to 0.8 MK (similarly to SPICE's Ne VIII). Overplotted is the photospheric line-of-sight magnetic field, \(B_{\mathrm{LOS}}\) contours, measured by SDO/HMI. Positive and negative magnetic polarities are shown in red and blue, respectively, with the color scale saturated at \(\pm 300\) G.}
    \label{fig:AIA}
\end{figure*}

The Helioseismic and Magnetic Imager (HMI; \citealt{2012HMI}) provides line-of-sight magnetograms that are used to examine the evolution of the underlying photospheric magnetic field and to identify the magnetic flux emergence associated with the formation of the AR. 
The magnetic field appears at first weak and fragmented (see Fig. \ref{fig:AIA} where HMI contours are overplotted), with small concentrations of opposite polarities close to each other. Over the following two days, the region undergoes substantial development, with the progressive emergence and expansion of the magnetic field. The opposite polarities become increasingly separated, forming a more extended bipolar configuration, with a positive leading polarity. The negative polarity develops into an elongated and fragmented structure, while the positive polarity has a more compact core cluster, as is typical in emerging flux regions \cite[and references therein]{2015VanDriel}. By January 11, the active region exhibits a well-developed bipolar magnetic configuration, with clearly separated magnetic polarities.

To characterize the evolution of the separation between the polarities, the center of mass of each polarity was computed and the distance projected along the solar surface. The evolution of the polarity separation has a rate of $\sim$0.6 Mm/h, increasing from about 14 Mm on January 9 at 15:34 to 43 Mm on January 11 at 13:46. 
The separation is not strictly monotonic: it decreases from 14.6 to 12.5 Mm between the first two epochs, which we attribute to the weak, fragmented state of the field at that time, where new flux appearing between existing concentrations shifts the centers of mass. We therefore quote the rate of $\sim$0.6 Mm/h as an average over the full interval.

\begin{figure}[ht]
    \centering
    \includegraphics[width=0.9\linewidth]{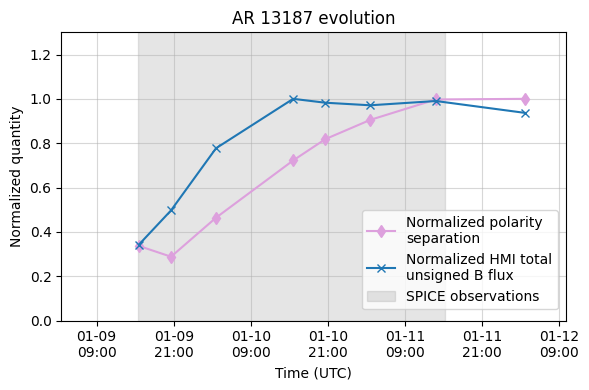}
    \caption{Evolution of the magnetic properties of AR 13187 from January 9, 15:34 to January 12, 03:34 (UTC), derived from SDO/HMI line-of-sight magnetograms. In blue: total unsigned magnetic flux, $\Phi = \int |B_\mathrm{los}|\,dA$, normalized to its maximum value of $1.9 \times 10^{21}$ Mx. In pink: separation between the flux-weighted centroids of the positive and negative polarities (dipole separation), normalized to its maximum value of 43.25~Mm. The shaded region indicates the time range of SPICE observations.}
    \label{fig:mag_evo}
\end{figure}

The evolution of the total unsigned magnetic flux and dipole separation is shown in Figure \ref{fig:mag_evo}. The dipole continues to separate after the flux reaches a peak, consistent with the findings of \cite[and references therein]{2015VanDriel} in a study of 57 bipolar active regions.

\section{Composition analysis}
\subsection{SPICE observations}
SPICE captured NOAA 13187 in 5 rasters taken every 12 hours between 2023 January 9 and 11, during its synoptic SPROUTS observations (available publicly on the Solar Orbiter Archive). The SPROUTS are recorded outside Solar Orbiter's remote-sensing windows and always pointed towards disk center. The SPROUTS observations provide repeated spectroscopic measurements of the region, allowing us to follow its temporal evolution. In this study, we focus primarily on emission from Mg, Ne, S, and O to investigate the evolution of the Mg/Ne and S/O ratios during the emergence and development of the AR. Specifically, we use the Ne VIII 770 \AA\, (logT = 5.8) and Mg IX 706 \AA\, (logT = 5.9), as well as S V 786 \AA\, (logT = 5.2) and O IV 787 \AA\, (logT = 5.2) lines. 

\begin{figure*}
    \centering
    \includegraphics[width=\linewidth]{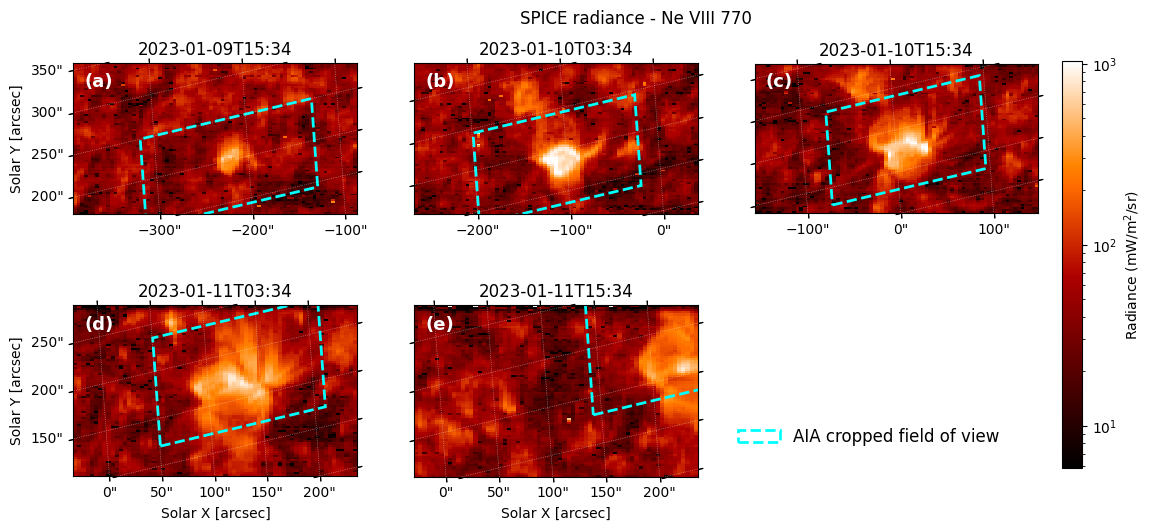}
    \caption{Zoomed-in SPICE observations in the Ne VIII 770 \AA\, spectral line (logT $\approx$ 5.8) showing the region of interest. The AIA boxes from Figure \ref{fig:AIA} are shown in the cyan rectangles.}
    \label{fig:SPICE}
\end{figure*}

\subsubsection{Methods}
We compute the relative FIP bias for both Mg IX 706 \AA / Ne VIII 770 \AA\,and S V 786 \AA / O IV 787 \AA\;using SPICE's integrated radiances, inferred differential emission measures (DEMs) and the CHIANTI v11 contribution functions ($C$). We used the updated constant pressure (10$^{15}$ cm$^{-3}$ K) ionization balance file. The calculated FIP bias can then be expressed as:
\begin{equation}
    \text{FIP}_{Bias} = \frac{I_{LF}}{I_{HF}}\left(\frac{A^{Ph}_{LF}}{A^{Ph}_{HF}}\frac{<C_{LF}, DEM>}{<C_{HF}, DEM>}\right)^{-1},
\end{equation}
where the subscripts $LF$ and $HF$ represent the low-FIP and high-FIP components.
This FIP bias is therefore a ratio of ratios -- the observed ratio of a low-FIP element to a high-FIP element divided by the photospheric model's ratio of the same elements -- provided that the DEM used is accurate.
Mg/Ne can be considered as a more classical approach to measure the FIP bias, since Mg has a low FIP (7.6 eV) and Ne a very high FIP (21.6 eV), while S/O involves the intermediate FIP element S (10.4 eV) and high FIP O (13.6 eV).
The DEM inversion uses only lines of high-FIP elements, namely O III 702, O III 703, Ne VIII 770, O IV 787 and O VI 1032, which still offer a good temperature coverage. The photospheric abundances are from \citet{2021Asplund}. We do not include the S V 786 line as it would be used for both DEM constraint and abundance calculation, which would make the S/O ratio circular. The contribution functions are blended: each includes all emission from lines within 0.2 \AA\ of the target transition (see Appendix \ref{sec:DEM}).

To ensure that only abundance variations are measured and not temperature changes, we further constrain the DEM inversion by checking independently observations from SDO/AIA, which provides additional sensitivity to the higher-temperature component. The resulting AIA DEMs are shown in Figure \ref{fig:dem_ax}. This additional analysis suggests that changes in the plasma temperature distribution are adequately captured by the DEM inversion and are unlikely to be the primary driver of the observed FIP bias variations. More details are provided in Appendix \ref{sec:DEM}. 

\subsubsection{Results}
\begin{figure}[h]
    \centering
    \includegraphics[width=\linewidth]{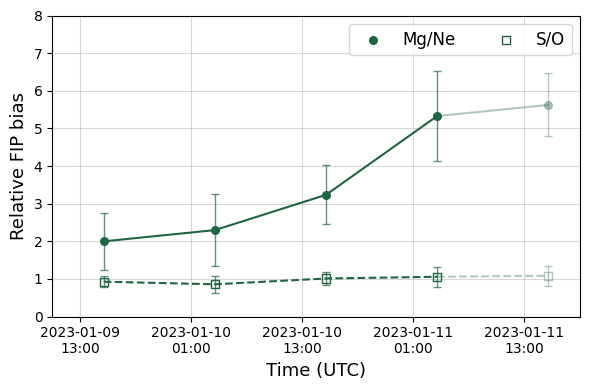}
    \caption{Overall FIP bias evolution across the whole AR. The solid line represents the Mg/Ne FIP bias, and the dashed line the S/O FIP bias. The final point (2023 January 11) and the segments leading to it are faded because only part of the active region was within the SPICE field of view; it is less reliable than the earlier points and should be interpreted with caution.}
    \label{fig:globalFIP}
\end{figure}

We first focus on the overall evolution of the FIP bias, depicted in Figure \ref{fig:globalFIP}. The Mg/Ne ratio starts within a quiet Sun range \citep{2018Young} abundance on January 9. After about 24 hours, the fractionation becomes evident in the Mg/Ne while S/O stays at a photospheric level during the whole period. 
The evolution of individual structures (loop, footpoint, and core), tracked on the SPICE intensity maps, is presented as an additional study in Appendix A. In all three zones, S/O remains at photospheric values, while Mg/Ne increases with time, with the footpoint reaching the highest values, although within the uncertainties.

We emphasize that the last data point at 15:34 on January 11 can be less precise than the other ones, since only part of the AR was captured in the SPICE FOV. 

The derived Mg/Ne FIP bias has a rate of increase of about 0.08 $\pm$ 0.02 h$^{-1}$, which is similar to earlier work. \cite{1997Widing,widing_rate_2001} found values of Mg/Ne around 3.1 and a rate of increase of 0.04 - 0.1 h$^{-1}$ using \textit{Skylab} observations. \cite{baker_coronal_2018} used Hinode/EIS measurements (Si X/S X) for EFRs and the rate of increase was in the range of 0.03 - 0.06 h$^{-1}$. NOAA 13187 is a small active region, larger than the emerging flux regions (EFRs) studied by \cite{baker_coronal_2018} but within the range of typical ARs. Its rate of increase falls above the upper end of the EFR range, which is consistent with a region of intermediate size.

We will now focus on the mechanisms that would fractionate the plasma to obtain these abundance changes, or lack thereof, in the case of sulfur. We will also explore mechanisms of transport from the chromosphere to the corona.

\section{Transport and fractionation mechanisms}

The case study presented here represents an unprecedented opportunity to investigate the mechanisms and timescales of plasma fractionation and transport.
The leading model explaining the FIP effect relies on the ponderomotive force \citep{laming_unified_2004}, a non-linear force exerted by Alfvén waves on ions. 
Resonant Alfvén waves preferentially accelerate only low-FIP elements; therefore we investigate the impact of resonance frequency on the fractionation. 

The Alfvén resonance frequency for AR 13187 (shown in Table \ref{table:res}) is estimated with the following steps: 
\begin{enumerate}
    \item The footpoints of the loops are designated as the center of mass of each of the dipole's polarities
    \item The magnetic field strength at 10 Mm above the photosphere is estimated through a PFSS extrapolation of the HMI data
    \item The loop length is estimated using a semi-circular arc -- which is a good approximation of a coronal loop shape \citep{2014Reale} -- the diameter being the separation between the two poles projected along the solar surface.
    \item The resonance angular frequency is computed as $\omega_{res} = 2\pi N\frac{v_A}{2L} \;\;\; ; v_A = \frac{B}{\sqrt{\mu_0\rho}}$, $v_A$ being the Alfvén speed, $L$ the length of the loop, N the frequency mode. $\rho$ is calculated as $\rho = 1.2m_pn_e$, where $m_p$ is the proton mass. The electron density, $n_e=10^9\;\text{cm}^{-3}$, is taken at the typical value for non-flaring active regions in the low corona \citep{2009Watanabe, 2009Young}.
\end{enumerate}

\begin{table*}
\centering
\begin{tabular}{cccccc}
\hline \hline \hspace{0.1cm}
Date & Dipole separation (Mm) & Loop length (Mm) & $v_A$ (km/s) & B$_{10}$ (G) & $\omega_{\mathrm{res}}$ (rad/s) \\
\hline
01-09 T 15:34 & 14.59   &  22.9 & 325.8 & 5.2 & 0.04        \\
01-09 T 20:34 & 12.48   &  19.6 & 1547.1 & 24.6 & 0.24         \\
01-10 T 03:34 & 20.12   &  31.6 & 4106.7 & 65.2 & 0.40         \\
01-10 T 15:34 & 31.32   &  49.2 & 4960.3 & 78.7 & 0.31         \\
01-10 T 20:34 & 35.48   &  55.7  & 4527.5 & 71.9 & 0.25         \\
01-11 T 03:34 & 39.25   &  61.6  & 3592.3 & 57.0 & 0.18         \\
01-11 T 13:46 & 43.25   &  67.9  & 2728.4 & 43.3 & 0.13        \\
\hline \hline
\end{tabular}
\caption{Dipole separation, loop length, Alfvén speed, magnetic field strength at 10 Mm and associated Alfvén resonance frequency for estimated semi-circular loops. The dates are the nearest HMI frame to each SPICE observation, and two additional dates for increased time resolution.} \label{table:res}
\end{table*}

\begin{figure}[h]
    \centering
    \includegraphics[width=\linewidth]{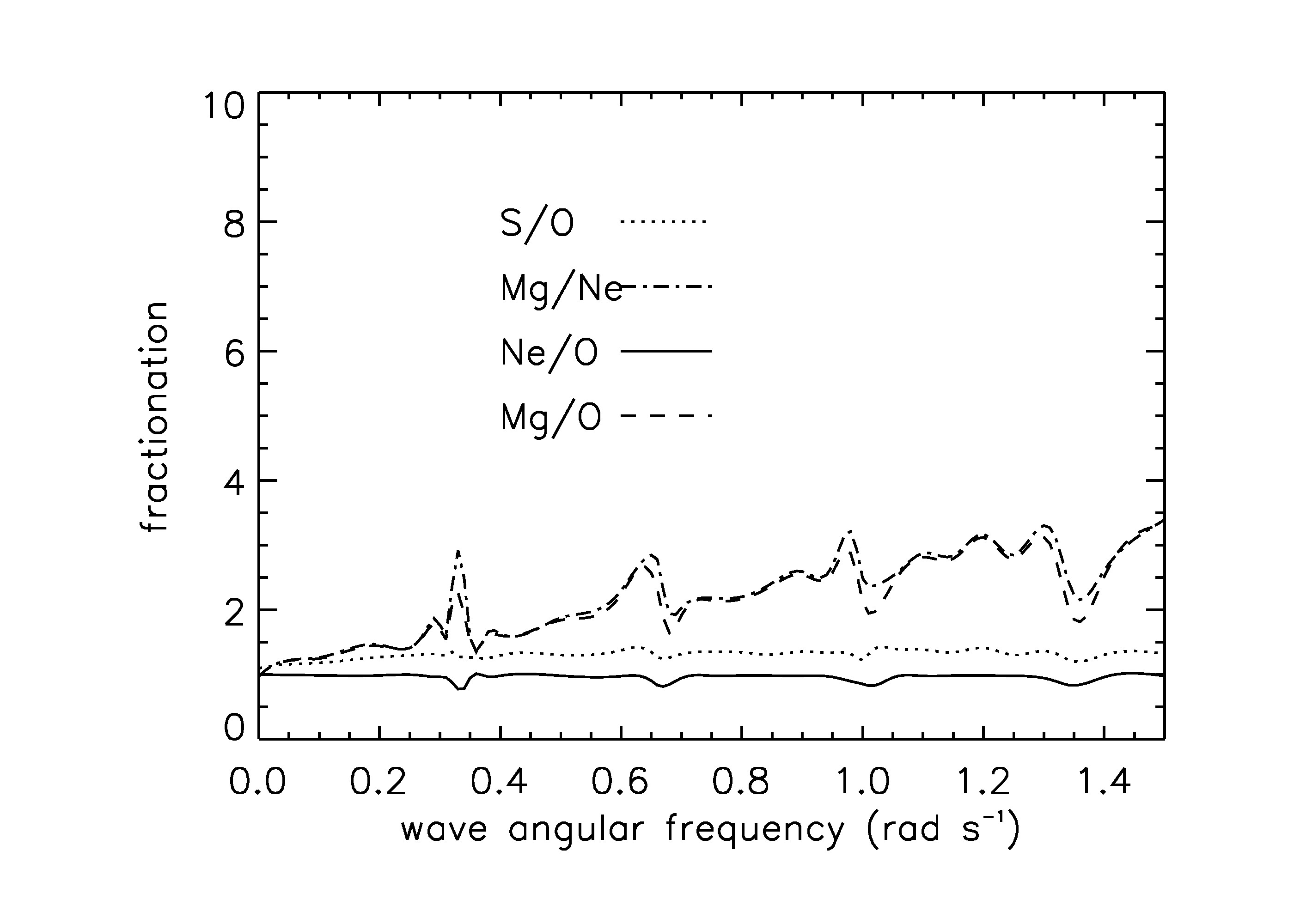}
    \caption{Predicted elemental fractionation as a function of Alfvén wave angular frequency ($\omega_{res}$) for a closed coronal loop with a magnetic field strength of 100 G and a length of 80 Mm. Model calculations provided by J. M. Laming (private communication), based on the ponderomotive force model described in \citet{Laming2026}.}
    \label{fig:resfreq_pondero}
\end{figure}

Given the simplifying assumptions used to estimate both the PFSS field strength and the semicircular loop geometry, these values should be regarded as characteristic frequencies rather than precise frequencies of the structure. In particular, PFSS extrapolations do not reproduce the detailed magnetic expansion through the chromosphere, which is precisely the region relevant to the ponderomotive fractionation process. For a closed loop of 80 Mm and a field strength of 100 G, we calculated the dependence of elemental fractionation on Alfvén wave frequency. This is illustrated in Figure \ref{fig:resfreq_pondero}, using the ponderomotive force model described by \citet{Laming2026}.

The model predicts that Mg/Ne and Mg/O fractionation is enhanced at the resonant frequencies of the loop, appearing as peaks at $ N \times (\omega \approx 0.33)$ rad s$^{-1}$, superposed on a baseline that rises with wave frequency, while S/O and Ne/O remain close to unity. In this calculation the total wave energy in the chromosphere-loop-chromosphere system is held fixed, so the peaks reflect a redistribution of wave energy into the upper chromosphere and corona when the loop is resonant rather than a larger energy input \citep{Laming2026}. The resonances have a finite width, because the waves are reflected from a range of chromospheric heights rather than from a sharp boundary, so the resonance condition need not be met precisely. Moderate changes in loop length, magnetic field or density are therefore unlikely to remove the fractionation \citep{Laming2026}.

The higher-order resonances become progressively broader, as higher-frequency Alfvén waves penetrate further into the chromosphere and are reflected over a wider range of heights. At lower magnetic field strengths, where resonance frequencies are reduced, individual harmonics may become more distinct. The contrasting behavior of Mg/Ne and S/O is consistent with our observations, although the model parameters differ slightly from those inferred for NOAA 13187, preventing a direct quantitative comparison. 

Because loop length, polarity separation and magnetic field values vary, $\omega_{res}$ sweeps across the harmonic structure of the model (Figure \ref{fig:resfreq_pondero}). Relating this to Figure \ref{fig:globalFIP}, the Mg/Ne bias rises slowly at first, increases more steeply during 10-11 January, and then flattens. Over the same period, $\omega_{res}$ rises from 0.04 to 0.40 rad s$^{-1}$, passing through the vicinity of the model's fundamental resonance ($\sim$0.33 rad s$^{-1}$) around 10 January, and then declines to 0.13 rad s$^{-1}$. Because the observed FIP bias reflects plasma that has accumulated over time rather than the instantaneous fractionation, a plateau is the expected outcome once $\omega_{res}$ moves away from the favorable window: enrichment stops building but is not rapidly erased. This is qualitatively consistent with the observed evolution, though we have not tested it quantitatively, which would require wave measurements and observations after emergence ends \citep{2015VanDriel}, which the present data does not provide.

Persistent Doppler flows of opposite sign at the two footpoints (Appendix B, Fig. \ref{fig:doppler}) provide a first, qualitative test of the transport scenario. Siphon flows, driven by a pressure difference between loop footpoints, are expected in coronal loops \citep{2014Reale}, and Alfvén waves can themselves generate such pressure variations \citep{2005Grappin}. In NOAA 13187, Ne VIII shows persistent upflows at the following-polarity footpoint and downflows at the leading one, each of the order of 5 km/s. At this speed, plasma crosses a $\sim$50 Mm loop in about 3 h, well below the $\sim$24 h delay before Mg/Ne enrichment appears, so flows alone cannot set that delay; they may instead govern how quickly fractionated plasma is redistributed within the loop system. 

Flare-driven chromospheric evaporation is unlikely to explain our results: no flares were reported, and evaporation of chromospheric material does not match the timescales observed in our region, as evaporation is usually observed from seconds to minutes \citep{Faurobert_Fang_Corbard_Ning_2012}. We cannot exclude upflows driven by small-scale heating, but in the ponderomotive picture such upflows would carry already-fractionated plasma, so they represent a transport route rather than an alternative to the fractionation mechanism.

\section{Summary and Discussion}

Active region AR 13187 was observed by SPICE for two days at 12 hour intervals shortly after it emerged. The Mg/Ne FIP bias rose from 2 to 5, while the S/O abundance ratio remained close to the photospheric value.

Previous studies have demonstrated that the evolution of elemental composition is closely linked to the magnetic environment and plasma transport. FIP enrichment timescales vary considerably between observations \citep{2023Mondal, Varesano2026} and do not necessarily increase monotonically with time, as reconnection and plasma mixing can modify the composition \citep{baker_fip_2015, baker_evolution_2022}. Furthermore, variations within and between active regions highlight the importance of local magnetic conditions and wave properties \citep{mihailescu_what_2022, mihailescu_intriguing_2023}. These findings suggest that FIP fractionation is a dynamic process governed by the interplay between magnetic evolution and plasma dynamics.\\

The contrasting evolution of Mg/Ne and S/O observed in NOAA 13187 provides an important constraint on the physical mechanisms responsible for the early development of the FIP effect. 
In the ponderomotive force model, resonant Alfvén waves in closed coronal loops concentrate the force at the top of the chromosphere \citep{laming_element_2019, kuroda_magnetic_2020}. There, hydrogen is being ionized, and the small residual neutral fraction of intermediate-FIP elements such as S diffuses back, so only true low-FIP elements are fractionated and S remains close to photospheric. When the force acts lower in the chromosphere, where hydrogen is still neutral, S can be fractionated alongside low-FIP elements. In the model this occurs for open fields strong enough to push the $\beta = 1$ layer to low altitudes \citep{kuroda_magnetic_2020}, and has been invoked for non-resonant waves in closed structures \citep{mihailescu_intriguing_2023}.

Similarly, \citet{Varesano2026} reported nearly constant photospheric S/O ratios during active region emergence phase. In contrast, sulfur enhancements have been observed in open-field structures \citep{2026ZP, Mzerguat2026} and regions where open and closed magnetic fields coexist \citep{Wallace2025}. Our observations extend these findings by showing that even as Mg/Ne enrichment progressively develops in a newly emerging active region, sulfur remains largely unfractionated. This selective enrichment favors a fractionation regime operating predominantly in the upper chromosphere, consistent with resonant Alfvén waves in closed magnetic loops. Although alternative fractionation and transport scenarios cannot be excluded, the simultaneous evolution of these two abundance ratios helps constrain the chromospheric conditions under which the FIP effect develops.

An important consideration is that the observed evolution of elemental composition depends on both the fractionation of ions and neutrals in the chromosphere and the subsequent transport of fractionated plasma into the corona. The gradual increase in Mg/Ne may therefore partly reflect the progressive supply and redistribution of fractionated material within the emerging loop system. Siphon flows driven by pressure differences between loop footpoints could contribute to this transport and potentially explain some of the spatial differences in composition. 

The timing of the enrichment provides a further constraint on where the responsible waves originate. When the active region first emerges, its composition is close to the quiet-Sun value, and the enrichment develops only as the coronal part of the loop system forms (Figure \ref{fig:AIA}. If the waves driving fractionation were generated in the lower atmosphere, for instance by photospheric or chromospheric motions, they would be available from the onset of emergence, and fractionation should proceed as soon as the loops are in place. A delay that follows the appearance of the coronal part of the structure instead favors waves that originate in the corona. Such waves are also more likely to be resonant with the loop.

The evolving magnetic geometry may also directly influence the fractionation process by modifying Alfvén wave propagation and resonance conditions. During flux emergence, the separation between the main magnetic polarities increases from approximately 14 to 43 Mm, accompanied by the formation and expansion of coronal loops. Changes in loop length, magnetic field strength, and density can shift the resonant frequencies of these structures, potentially modifying the ponderomotive force responsible for fractionation. The simultaneous evolution of magnetic geometry and Mg/Ne enrichment therefore suggests a possible connection between loop development and the establishment of the FIP effect, although the wave properties cannot be directly constrained by the present observations. \\

Our SPICE observations demonstrate that a substantial low-FIP element abundance enrichment can develop within two days of active region emergence, while sulfur abundances remain close to photospheric. This selective fractionation favors a regime consistent with resonant Alfvén waves in closed magnetic structures. By resolving the early evolution of both elemental composition and magnetic geometry, these observations provide constraints on the conditions under which the FIP effect develops. However, distinguishing changes in fractionation efficiency from the transport of already fractionated plasma will require simultaneous measurements of plasma flows, wave properties, and magnetic topology.


\begin{acknowledgements}
These efforts at SwRI for Solar Orbiter SPICE are supported by NASA under GSFC subcontract \#80GSFC20C0053 to Southwest Research Institute. The development of SPICE has been funded by ESA member states and ESA. It was built and is operated by a multi-national consortium of research institutes supported by their respective funding agencies: STFC RAL (UKSA, hardware lead), IAS (CNES, operations lead), GSFC (NASA), MPS (DLR), PMOD/WRC (Swiss Space Office), SwRI (NASA), UiO (Norwegian Space Agency). P.R.Y. acknowledges funding from the Solar Orbiter SPICE project, and the GSFC Internal  Scientist Funding Model competitive work package program. JML was supported by basic research funds of the Office of Naval Research, and by NASA HSR Grant NNH22OB102. D.B. acknowledges support from the Science and Technology Facilities Council (STFC) through award UKR15118, "Long-term studies of active regions and their eruptive phenomena".
This research used the open source \texttt{sospice}\footnote{\url{https://github.com/solo-spice/sospice}} Python package, Fiasco \citep{Barnes2024}, the CHIANTI database version 11 \citep{Dufresne2024}, AstroPy and SunPy.
\end{acknowledgements}

\appendix

\section{FIP bias by zone}
\begin{figure}[ht]
    \centering
    \includegraphics[width=.9\linewidth]{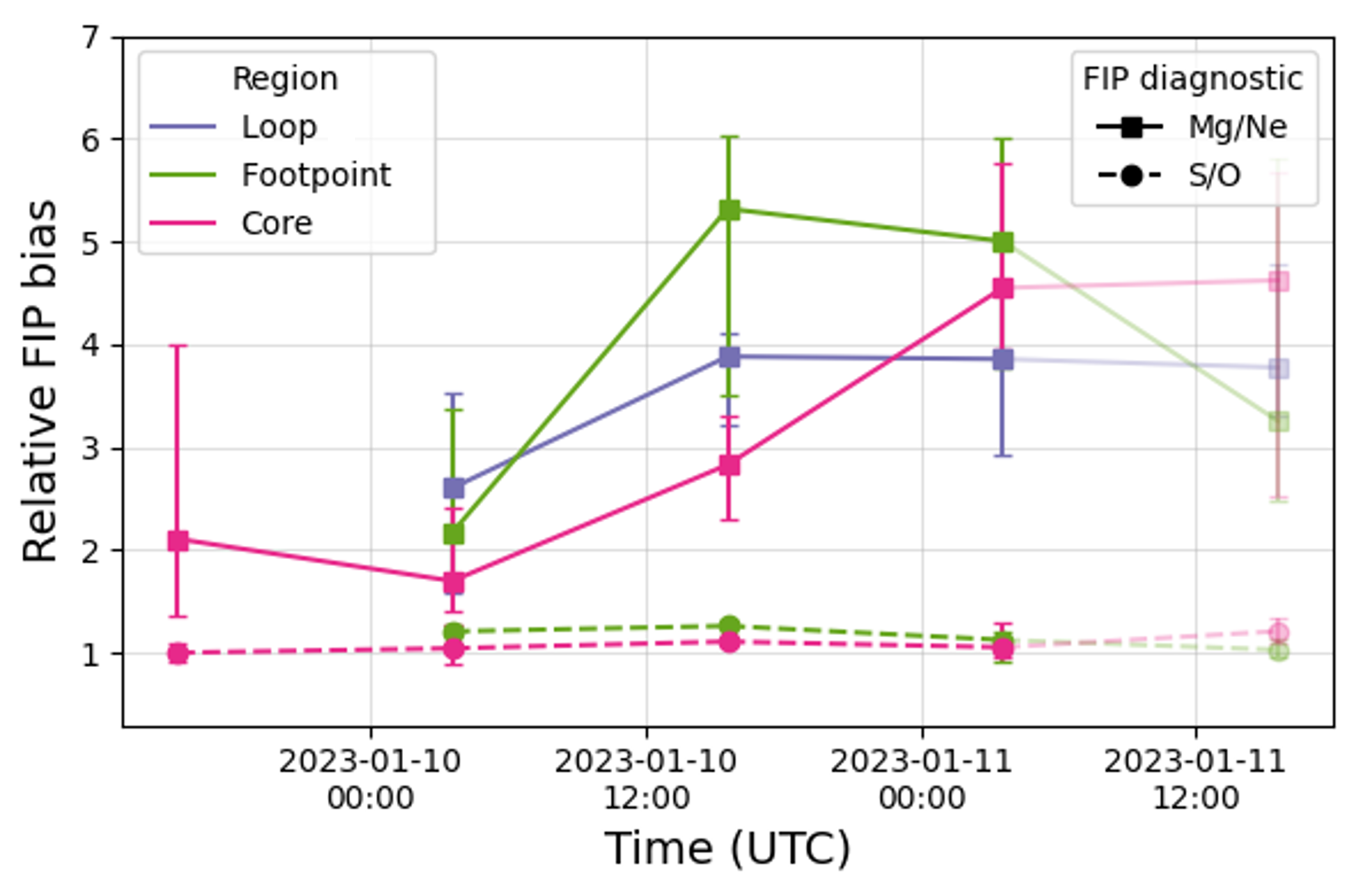}
    \includegraphics[width=.9\linewidth]{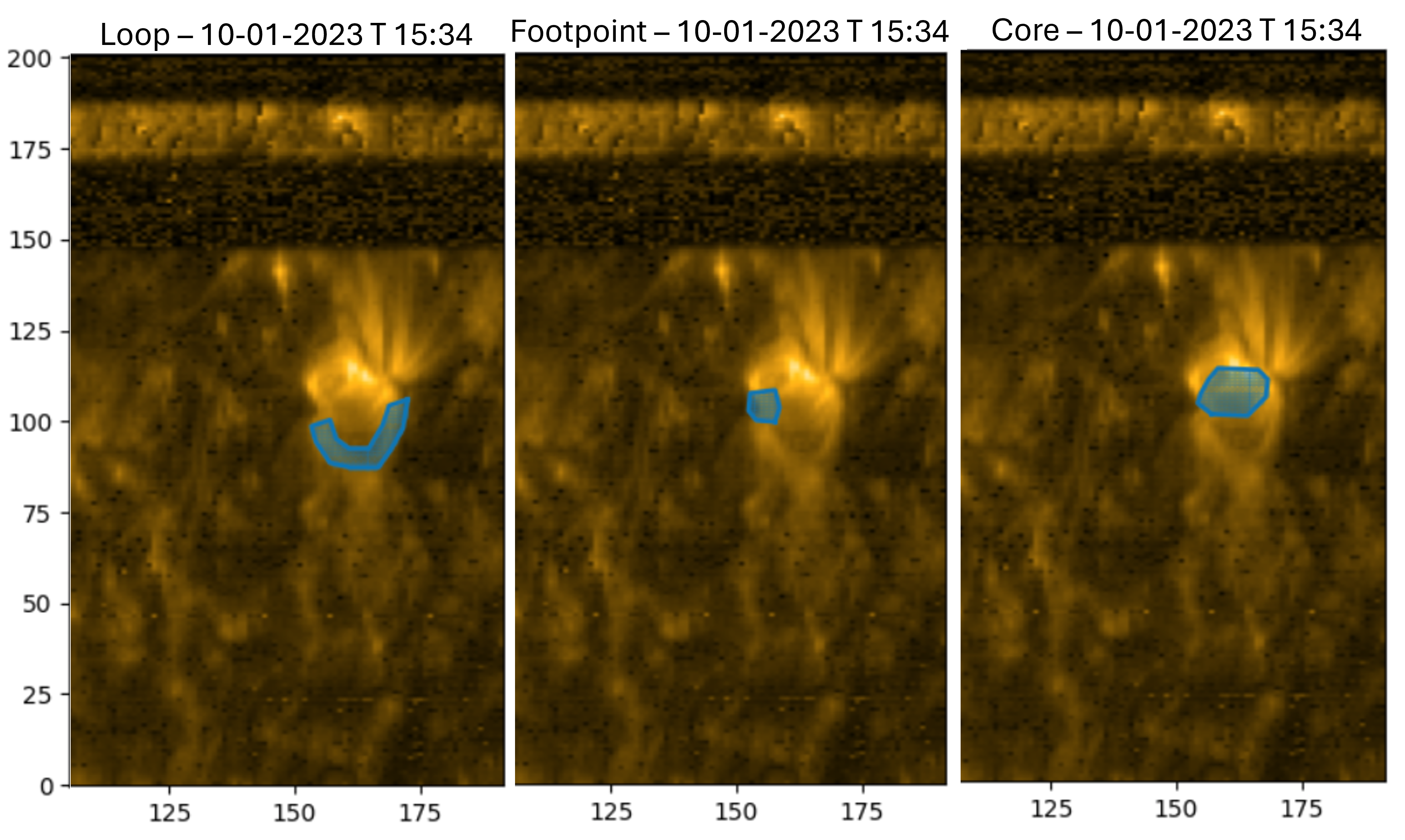}
    \caption{FIP bias tracking different features in the active region. The pink curves depict the core evolution in both S/O (dashed) and Mg/Ne (solid). The green curve corresponds to one footpoint located in the leading polarity of the AR. Lastly, the purple curve (only seen in Mg/Ne) shows the evolution of a fan loop. The last date is faded as only half of the AR is present in the FOV.}
    \label{fig:zonesFIP}
\end{figure}

Results of feature tracking are shown in Figure \ref{fig:zonesFIP}. Both core and footpoint are observed in both ratios, and the loop component is only tracked with Mg/Ne because it is not visible at the lower temperatures of S V and O IV.
All zones were tracked by eye on the SPICE intensity maps. The spatial evolution of the FIP is very similar to that in Figure \ref{fig:globalFIP}. S/O stays constant at photospheric values for all different zones, while Mg/Ne shows quite different behaviors for all features. 
The loop already shows moderate enrichment when it first becomes identifiable, with a Mg/Ne FIP bias of approximately 2.6, increasing to around 3.9 by January 10 at 15:34 UT and subsequently remaining relatively stable. The footpoint exhibits a more rapid increase, reaching a FIP bias of approximately 5.3 at the same time, while the core remains less enriched, at approximately 2.9. 
By January 11, the core reaches a FIP bias of approximately 4.6, approaching the values observed in the other regions. These results suggest that Mg/Ne enrichment develops at different rates across the emerging magnetic structure, with the footpoint exhibiting an earlier and more pronounced enhancement than the core. 
The enhanced footpoint FIP bias may reflect its proximity to the chromospheric site of fractionation, where, in the ponderomotive model of \cite{laming_element_2019}, plasma is enriched in low-FIP elements before being transported into the loop. The loop and core plasma may be more diluted by mixing with less-fractionated material or by line-of-sight contribution from the background. The constant S/O at photospheric values is consistent with fractionation at the top of the chromosphere, as opposed to the lower-chromosphere regime associated with torsional waves.

However, uncertainties and limited temporal sampling prevent a precise determination of the relative enrichment timescales; therefore, our results remain speculative.

\section{Doppler velocity maps and footpoint flows}
\begin{figure*}[ht]
    \centering
    \includegraphics[width=\linewidth]{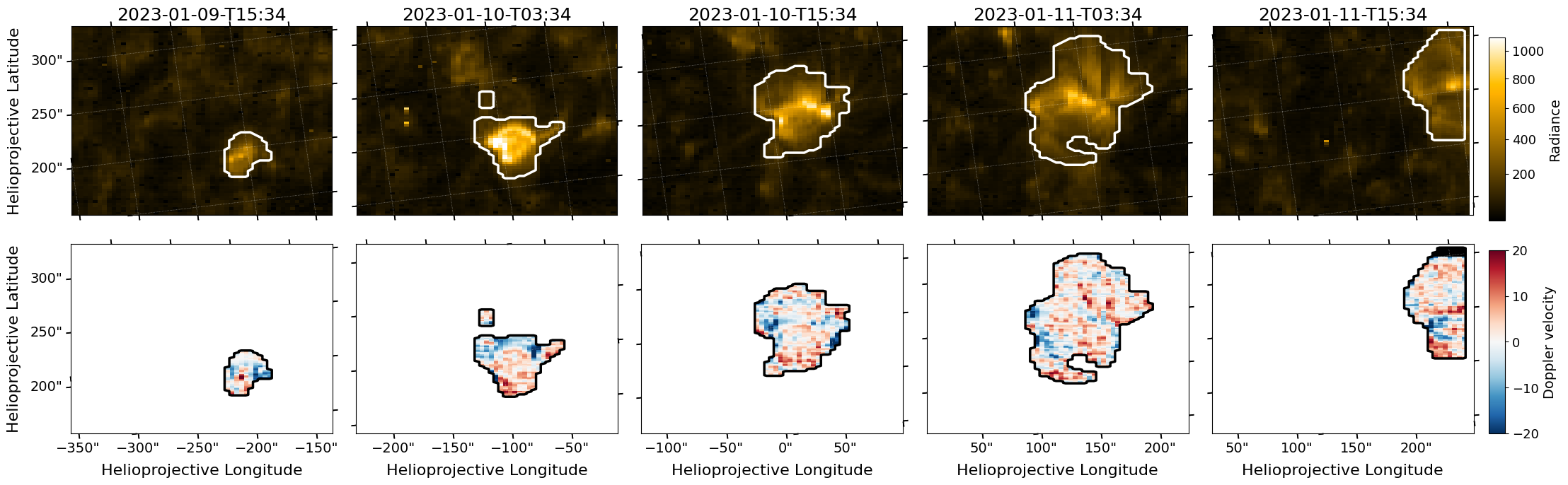}
    \caption{Top panel: SPICE Ne VIII radiance maps, with contours showing the zone on which the FIP bias was computed. Bottom panel: Doppler maps from the Ne VIII line, with the same contours as the top panel. The velocity range is limited to $\pm$ 20 km/s. The upflows (negative velocities, towards the observer) are shown in blue and downflows (positive velocities) in red. The values outside the contour are set to zero for easier viewing.}
    \label{fig:doppler}
\end{figure*}

SPICE Doppler velocity maps have been computed using \cite{Plowman2026} method, where the uncertainty of SPICE Doppler flows is estimated to be less than 5 km/s, and convincing comparison with IRIS data has been demonstrated. The Doppler maps and corresponding radiance maps, with NOAA 13187 outlined, are shown in Figure \ref{fig:doppler}. Significant outflows are persistent in the negative (following) polarity footpoint, while the leading footpoint exhibits downflows. The average speed of these flows are $\pm$ 5 km/s, on the lower end of the range given by \cite{2014Reale}. This supports the hypothesis that fractionated plasma is transported along the loops with, among others, siphon flows.

\section{DEM constraints and computation}\label{sec:DEM}
\begin{figure*}[ht]
     \centering
     \includegraphics[width=0.7\linewidth]{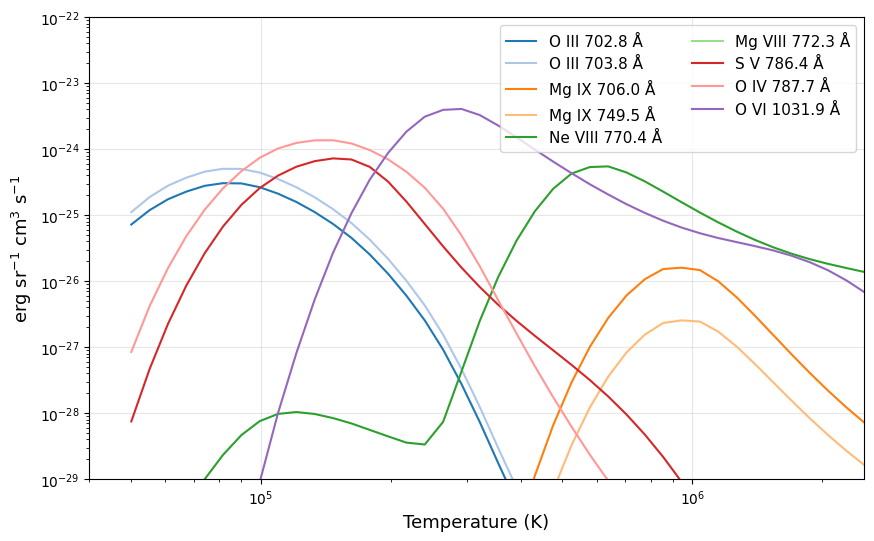}
     \caption{Contribution functions from CHIANTI v11 database, and an ionization balance calculated at a constant pressure (10$^{15}$ cm$^{-3}$ K). The O and Ne lines are used for the DEM inversion.}
     \label{fig:contrib}
 \end{figure*}

 The contribution functions are computed with the CHIANTI v11 database and the fiasco package. They include all emission from lines within 0.2 \AA\;of the target transition to account for other line contributions, even though those are often minimal. The contribution functions without their abundance factors are shown in Figure \ref{fig:contrib}.

Abundance changes can be difficult to discriminate from temperature changes if the two lines used in the ratio do not have a very similar contribution function. The S V and O IV contribution functions have a similar shape near their peaks (Fig. \ref{fig:contrib}), and so the ratio is not expected to be temperature sensitive. However, the Ne VIII and Mg IX functions are significantly different. In particular, the peak of the Ne VIII function is at a lower temperature than that of the Mg IX function, and the Ne VIII function has an extended tail at high temperatures.  The SPICE DEM constrains the cooler temperatures, but does not constrain the DEM at temperatures above logT=6.2, which could impact the derived FIP bias.  Here we use AIA data to investigate if changes in the DEM at high temperatures could be responsible for the Mg/Ne FIP bias variations. The shape and peak of the DEM indicate if there is sudden heating happening, or if all observations have a similar temperature distribution.

\begin{figure*}
    \centering
    \includegraphics[width=\linewidth]{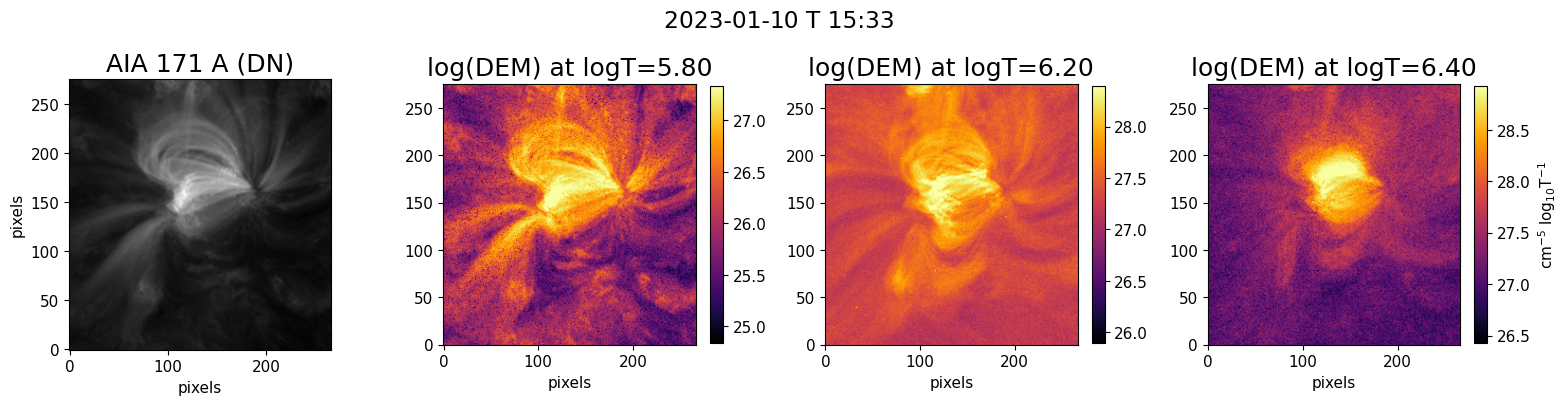}
    \includegraphics[width=0.45\linewidth]{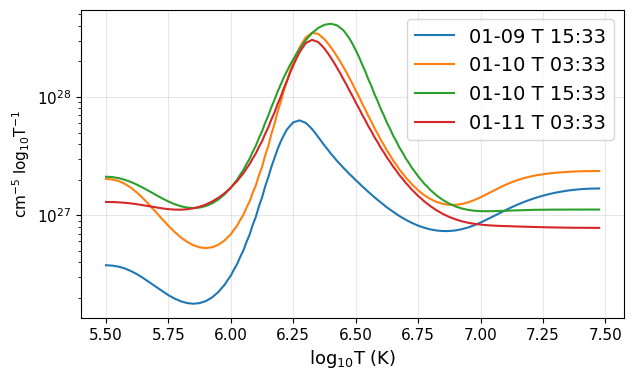}
    \includegraphics[width=0.43\linewidth]{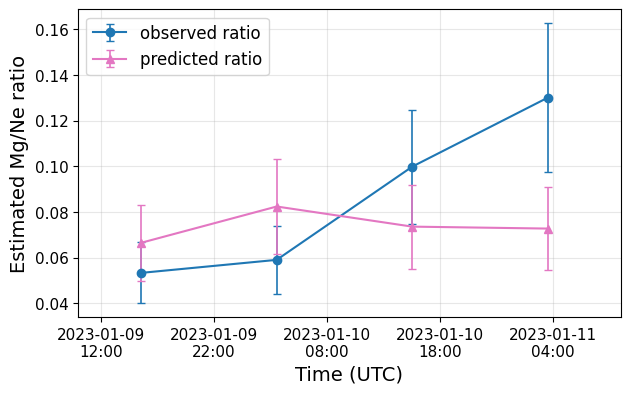}
    \caption{AIA DEM analysis and Mg/Ne ratios for AR 13187. Top row: AIA 171 Å cropped image and corresponding DEM maps at log$_{10}$T = 5.8, 6.2 and 6.4 for 2023-01-10 15:33 UT. Bottom left: AIA DEM as a function of temperature at the four times with complete AIA coverage, averaged over a 60x60 px zone over AR 13187. Bottom right: SPICE observed Mg IX 706 Å / Ne VIII 770 Å intensity ratios (blue) vs. those that would be expected solely based on that AIA DEM thermal variation (pink). This demonstrates that the ratio variation is not due to the DEM.}
    \label{fig:dem_ax}
\end{figure*}

SPICE and specifically the SPROUTS observations have a limited temperature coverage, and a weak temperature constraint. 
Computing a DEM from AIA alongside the DEM inferred from SPICE gives an independent check on the SPICE results. AIA's broadband channels are dominated by iron lines, so the AIA DEM shape depends only weakly on the assumed abundances and provides a constraint on the thermal structure over the same field of view. We focus on the temperature range where Mg IX 706 is emitted (logT = 5.8 to 6.2, see Figure \ref{fig:contrib}). In Figure \ref{fig:dem_ax}, the bottom left panel shows the DEM computed with AIA images corresponding to the first four SPICE rasters studied. 

To test whether the increase in Mg/Ne FIP bias could arise from changes in the thermal structure of the region rather than in composition, we used the AIA DEMs, which are independent of the SPICE line intensities, to predict the Mg IX 706 Å / Ne VIII 770 Å  intensity ratio assuming photospheric abundances (\citealt{2021Asplund} for both elements). Because Ne VIII and Mg IX form at log T $\approx$ 5.8 and 5.9, respectively, their ratio is sensitive to the slope of the DEM between these temperatures; a changing DEM could therefore mimic a change in Mg/Ne. Fig. \ref{fig:dem_ax} (bottom right) shows that the predicted ratio varies by only 11\% of its mean over the period from January 9, 15:34 to January 11, 03:34, whereas the observed ratio exhibits a monotonic increase and varies by more than 50\% of its mean value. The increase in FIP bias from $\sim$1.9 to $\sim$5 corresponds to a factor of $\sim$2.7 change in the observed ratio, far exceeding the variation expected from DEM evolution. We therefore conclude that the increase in Mg/Ne is due to a real change in the relative abundance. The initial value (1.9 $\pm$ 0.7) is consistent with the quiet-Sun value of 1.6 $\pm$ 0.6 \citep{2018Young}, indicating the region started with a quiet-Sun-like composition and then became progressively more fractionated.

\bibliography{sample701}{}

\begin{thebibliography}{}
\expandafter\ifx\csname natexlab\endcsname\relax\def\natexlab#1{#1}\fi
\providecommand{\url}[1]{\href{#1}{#1}}
\providecommand{\dodoi}[1]{doi:~\href{http://doi.org/#1}{\nolinkurl{#1}}}
\providecommand{\doeprint}[1]{\href{http://ascl.net/#1}{\nolinkurl{http://ascl.net/#1}}}
\providecommand{\doarXiv}[1]{\href{https://arxiv.org/abs/#1}{\nolinkurl{https://arxiv.org/abs/#1}}}

\bibitem[{M. {Asplund} {et~al.}(2021){Asplund}, {Amarsi}, \& {Grevesse}}]{2021Asplund}
{Asplund}, M., {Amarsi}, A.~M., \& {Grevesse}, N. 2021, \bibinfo{title}{{The chemical make-up of the Sun: A 2020 vision},} \aap, 653, A141, \dodoi{10.1051/0004-6361/202140445}

\bibitem[{D. Baker {et~al.}(2018)Baker, Brooks, Driel-Gesztelyi, James, Démoulin, Long, Warren, \& Williams}]{baker_coronal_2018}
Baker, D., Brooks, D.~H., Driel-Gesztelyi, L.~V., {et~al.} 2018, \bibinfo{title}{Coronal {Elemental} {Abundances} in {Solar} {Emerging} {Flux} {Regions},} The Astrophysical Journal, 856, 71, \dodoi{10.3847/1538-4357/aaadb0}

\bibitem[{D. Baker {et~al.}(2015)Baker, Brooks, Démoulin, Yardley, Driel-Gesztelyi, Long, \& Green}]{baker_fip_2015}
Baker, D., Brooks, D.~H., Démoulin, P., {et~al.} 2015, \bibinfo{title}{{FIP} {BIAS} {EVOLUTION} {IN} {A} {DECAYING} {ACTIVE} {REGION},} The Astrophysical Journal, 802, 104, \dodoi{10.1088/0004-637X/802/2/104}

\bibitem[{D. Baker {et~al.}(2022)Baker, Green, Brooks, Démoulin, Van Driel-Gesztelyi, Mihailescu, To, Long, Yardley, Janvier, \& Valori}]{baker_evolution_2022}
Baker, D., Green, L.~M., Brooks, D.~H., {et~al.} 2022, \bibinfo{title}{Evolution of {Plasma} {Composition} in an {Eruptive} {Flux} {Rope},} The Astrophysical Journal, 924, 17, \dodoi{10.3847/1538-4357/ac32d2}

\bibitem[{W. Barnes {et~al.}(2024)Barnes, Stansby, Murphy, Reep, Hayes, \& Mumford}]{Barnes2024}
Barnes, W., Stansby, D., Murphy, N., {et~al.} 2024, wtbarnes/fiasco: v0.2.3, v0.2.3 Zenodo, \dodoi{10.5281/zenodo.10612118}

\bibitem[{D.~H. {Brooks} {et~al.}(2015){Brooks}, {Ugarte-Urra}, \& {Warren}}]{2015Brooks}
{Brooks}, D.~H., {Ugarte-Urra}, I., \& {Warren}, H.~P. 2015, \bibinfo{title}{{Full-Sun observations for identifying the source of the slow solar wind},} Nature Communications, 6, 5947, \dodoi{10.1038/ncomms6947}

\bibitem[{J.~W. {Brosius} {et~al.}(2008){Brosius}, {Rabin}, {Thomas}, \& {Landi}}]{2008Brosius}
{Brosius}, J.~W., {Rabin}, D.~M., {Thomas}, R.~J., \& {Landi}, E. 2008, \bibinfo{title}{{Analysis of a Solar Coronal Bright Point Extreme Ultraviolet Spectrum from the EUNIS Sounding Rocket Instrument},} \apj, 677, 781, \dodoi{10.1086/528930}

\bibitem[{R.~P. {Dufresne} {et~al.}(2024){Dufresne}, {Del Zanna}, {Young}, {Dere}, {Deliporanidou}, {Barnes}, \& {Landi}}]{Dufresne2024}
{Dufresne}, R.~P., {Del Zanna}, G., {Young}, P.~R., {et~al.} 2024, \bibinfo{title}{{CHIANTI{\textemdash}An Atomic Database for Emission Lines{\textemdash}Paper. XVIII. Version 11, Advanced Ionization Equilibrium Models: Density and Charge Transfer Effects},} \apj, 974, 71, \dodoi{10.3847/1538-4357/ad6765}

\bibitem[{M. Faurobert {et~al.}(2012)Faurobert, Fang, Corbard, \& Ning}]{Faurobert_Fang_Corbard_Ning_2012}
Faurobert, M., Fang, C., Corbard, T., \& Ning, Z. 2012, \bibinfo{title}{Chromospheric Evaporation in Solar Flares,} European Astronomical Society Publications Series, 55, 245–249, \dodoi{10.1051/eas/1255034}

\bibitem[{R. {Grappin} {et~al.}(2005){Grappin}, {L{\'e}orat}, \& {Habbal}}]{2005Grappin}
{Grappin}, R., {L{\'e}orat}, J., \& {Habbal}, S.~R. 2005, \bibinfo{title}{{Siphon flows and oscillations in long coronal loops due to Alfv{\'e}n waves},} \aap, 437, 1081, \dodoi{10.1051/0004-6361:20052745}

\bibitem[{N. Kuroda \& J.~M. Laming(2020)Kuroda \& Laming}]{kuroda_magnetic_2020}
Kuroda, N., \& Laming, J.~M. 2020, \bibinfo{title}{Magnetic {Field} {Geometry} and {Composition} {Variation} in {Slow} {Solar} {Winds}: {The} {Case} of {Sulfur},} The Astrophysical Journal, 895, 36, \dodoi{10.3847/1538-4357/ab8870}

\bibitem[{J.~M. Laming(2004)Laming}]{laming_unified_2004}
Laming, J.~M. 2004, \bibinfo{title}{A {Unified} {Picture} of the {First} {Ionization} {Potential} and {Inverse} {First} {Ionization} {Potential} {Effects},} The Astrophysical Journal, 614, 1063, \dodoi{10.1086/423780}

\bibitem[{J.~M. Laming(2015)Laming}]{laming_fip_2015}
Laming, J.~M. 2015, \bibinfo{title}{The {FIP} and {Inverse} {FIP} {Effects} in {Solar} and {Stellar} {Coronae},} Living Reviews in Solar Physics, 12, 2, \dodoi{10.1007/lrsp-2015-2}

\bibitem[{J.~M. Laming(2017)Laming}]{laming_first_2017}
Laming, J.~M. 2017, \bibinfo{title}{The {First} {Ionization} {Potential} {Effect} from the {Ponderomotive} {Force}: {On} the {Polarization} and {Coronal} {Origin} of {Alfvén} {Waves},} The Astrophysical Journal, 844, 153, \dodoi{10.3847/1538-4357/aa7cf1}

\bibitem[{J.~M. Laming(2026)Laming}]{Laming2026}
Laming, J.~M. 2026, \bibinfo{title}{Twenty-one years of the ponderomotive force model of the first ionization potential effect,} Philosophical Transactions of the Royal Society A: Mathematical, Physical and Engineering Sciences, 384, 20250182, \dodoi{10.1098/rsta.2025.0182}

\bibitem[{J.~M. Laming {et~al.}(2019)Laming, Vourlidas, Korendyke, Chua, Cranmer, Ko, Kuroda, Provornikova, Raymond, Raouafi, Strachan, Tun-Beltran, Weberg, \& Wood}]{laming_element_2019}
Laming, J.~M., Vourlidas, A., Korendyke, C., {et~al.} 2019, \bibinfo{title}{Element {Abundances}: {A} {New} {Diagnostic} for the {Solar} {Wind},} The Astrophysical Journal, 879, 124, \dodoi{10.3847/1538-4357/ab23f1}

\bibitem[{J.~R. {Lemen} {et~al.}(2012){Lemen}, {Title}, {Akin}, {Boerner}, {Chou}, {Drake}, {Duncan}, {Edwards}, {Friedlaender}, {Heyman}, {Hurlburt}, {Katz}, {Kushner}, {Levay}, {Lindgren}, {Mathur}, {McFeaters}, {Mitchell}, {Rehse}, {Schrijver}, {Springer}, {Stern}, {Tarbell}, {Wuelser}, {Wolfson}, {Yanari}, {Bookbinder}, {Cheimets}, {Caldwell}, {Deluca}, {Gates}, {Golub}, {Park}, {Podgorski}, {Bush}, {Scherrer}, {Gummin}, {Smith}, {Auker}, {Jerram}, {Pool}, {Soufli}, {Windt}, {Beardsley}, {Clapp}, {Lang}, \& {Waltham}}]{2012AIA}
{Lemen}, J.~R., {Title}, A.~M., {Akin}, D.~J., {et~al.} 2012, \bibinfo{title}{{The Atmospheric Imaging Assembly (AIA) on the Solar Dynamics Observatory (SDO)},} \solphys, 275, 17, \dodoi{10.1007/s11207-011-9776-8}

\bibitem[{M.~S. {Madjarska}(2019){Madjarska}}]{Madjarska2019}
{Madjarska}, M.~S. 2019, \bibinfo{title}{{Coronal bright points},} Living Reviews in Solar Physics, 16, 2, \dodoi{10.1007/s41116-019-0018-8}

\bibitem[{J.~P. {Meyer}(1985){Meyer}}]{meyer_1985}
{Meyer}, J.~P. 1985, \bibinfo{title}{{Solar-stellar outer atmospheres and energetic particles, and galactic cosmic rays},} \apjs, 57, 173, \dodoi{10.1086/191001}

\bibitem[{T. Mihailescu {et~al.}(2022)Mihailescu, Baker, Green, Van Driel-Gesztelyi, Long, Brooks, \& To}]{mihailescu_what_2022}
Mihailescu, T., Baker, D., Green, L.~M., {et~al.} 2022, \bibinfo{title}{What {Determines} {Active} {Region} {Coronal} {Plasma} {Composition}?} The Astrophysical Journal, 933, 245, \dodoi{10.3847/1538-4357/ac6e40}

\bibitem[{T. Mihailescu {et~al.}(2023)Mihailescu, Brooks, Laming, Baker, Green, James, Long, Van Driel-Gesztelyi, \& Stangalini}]{mihailescu_intriguing_2023}
Mihailescu, T., Brooks, D.~H., Laming, J.~M., {et~al.} 2023, \bibinfo{title}{Intriguing {Plasma} {Composition} {Pattern} in a {Solar} {Active} {Region}: {A} {Result} of {Nonresonant} {Alfvén} {Waves}?} The Astrophysical Journal, 959, 72, \dodoi{10.3847/1538-4357/ad05bf}

\bibitem[{B. {Mondal} {et~al.}(2023){Mondal}, {Vadawale}, {Del Zanna}, {Mithun}, {Sarkar}, {Mason}, {Janardhan}, \& {Bhardwaj}}]{2023Mondal}
{Mondal}, B., {Vadawale}, S.~V., {Del Zanna}, G., {et~al.} 2023, \bibinfo{title}{{Evolution of Elemental Abundances in Hot Active Region Cores from Chandrayaan-2 XSM Observations},} \apj, 955, 146, \dodoi{10.3847/1538-4357/acdeeb}

\bibitem[{D. {M{\"u}ller} {et~al.}(2020){M{\"u}ller}, {St. Cyr}, {Zouganelis}, {Gilbert}, {Marsden}, {Nieves-Chinchilla}, {Antonucci}, {Auch{\`e}re}, {Berghmans}, {Horbury}, {Howard}, {Krucker}, {Maksimovic}, {Owen}, {Rochus}, {Rodriguez-Pacheco}, {Romoli}, {Solanki}, {Bruno}, {Carlsson}, {Fludra}, {Harra}, {Hassler}, {Livi}, {Louarn}, {Peter}, {Sch{\"u}hle}, {Teriaca}, {del Toro Iniesta}, {Wimmer-Schweingruber}, {Marsch}, {Velli}, {De Groof}, {Walsh}, \& {Williams}}]{Muller2020}
{M{\"u}ller}, D., {St. Cyr}, O.~C., {Zouganelis}, I., {et~al.} 2020, \bibinfo{title}{{The Solar Orbiter mission. Science overview},} \aap, 642, A1, \dodoi{10.1051/0004-6361/202038467}

\bibitem[{S. Mzerguat {et~al.}(2026)Mzerguat, Janvier, Buchlin, Baker, To, Long, \& Prado}]{Mzerguat2026}
Mzerguat, S., Janvier, M., Buchlin, E., {et~al.} 2026, \bibinfo{title}{Sulfur fractionation in coronal plumes as observed by Solar Orbiter/Spectral Imaging of the Coronal Environment,} Philosophical Transactions of the Royal Society A: Mathematical, Physical and Engineering Sciences, 384, 20250253, \dodoi{10.1098/rsta.2025.0253}

\bibitem[{W.~D. {Pesnell} {et~al.}(2012){Pesnell}, {Thompson}, \& {Chamberlin}}]{2012SDO}
{Pesnell}, W.~D., {Thompson}, B.~J., \& {Chamberlin}, P.~C. 2012, \bibinfo{title}{{The Solar Dynamics Observatory (SDO)},} \solphys, 275, 3, \dodoi{10.1007/s11207-011-9841-3}

\bibitem[{J.~E. {Plowman} {et~al.}(2026){Plowman}, {Hassler}, {Molnar}, {Shrivastav}, {Varesano}, {Auch{\`e}re}, {Fludra}, {Kucera}, {Wang}, \& {Zhu}}]{Plowman2026}
{Plowman}, J.~E., {Hassler}, D.~M., {Molnar}, M.~E., {et~al.} 2026, \bibinfo{title}{{A new method of deriving Doppler velocities for Solar Orbiter SPICE},} \aap, 706, A171, \dodoi{10.1051/0004-6361/202555756}

\bibitem[{F. {Reale}(2014){Reale}}]{2014Reale}
{Reale}, F. 2014, \bibinfo{title}{{Coronal Loops: Observations and Modeling of Confined Plasma},} Living Reviews in Solar Physics, 11, 4, \dodoi{10.12942/lrsp-2014-4}

\bibitem[{P.~H. {Scherrer} {et~al.}(2012){Scherrer}, {Schou}, {Bush}, {Kosovichev}, {Bogart}, {Hoeksema}, {Liu}, {Duvall}, {Zhao}, {Title}, {Schrijver}, {Tarbell}, \& {Tomczyk}}]{2012HMI}
{Scherrer}, P.~H., {Schou}, J., {Bush}, R.~I., {et~al.} 2012, \bibinfo{title}{{The Helioseismic and Magnetic Imager (HMI) Investigation for the Solar Dynamics Observatory (SDO)},} \solphys, 275, 207, \dodoi{10.1007/s11207-011-9834-2}

\bibitem[{ {SPICE Consortium} {et~al.}(2020){SPICE Consortium}, {Anderson}, {Appourchaux}, {Auch{\`e}re}, {Aznar Cuadrado}, {Barbay}, {Baudin}, {Beardsley}, {Bocchialini}, {Borgo}, {Bruzzi}, {Buchlin}, {Burton}, {B{\"u}chel}, {Caldwell}, {Caminade}, {Carlsson}, {Curdt}, {Davenne}, {Davila}, {Deforest}, {Del Zanna}, {Drummond}, {Dubau}, {Dumesnil}, {Dunn}, {Eccleston}, {Fludra}, {Fredvik}, {Gabriel}, {Giunta}, {Gottwald}, {Griffin}, {Grundy}, {Guest}, {Gyo}, {Haberreiter}, {Hansteen}, {Harrison}, {Hassler}, {Haugan}, {Howe}, {Janvier}, {Klein}, {Koller}, {Kucera}, {Kouliche}, {Marsch}, {Marshall}, {Marshall}, {Matthews}, {McQuirk}, {Meining}, {Mercier}, {Morris}, {Morse}, {Munro}, {Parenti}, {Pastor-Santos}, {Peter}, {Pfiffner}, {Phelan}, {Philippon}, {Richards}, {Rogers}, {Sawyer}, {Schlatter}, {Schmutz}, {Sch{\"u}hle}, {Shaughnessy}, {Sidher}, {Solanki}, {Speight}, {Spescha}, {Szwec}, {Tamiatto}, {Teriaca}, {Thompson}, {Tosh}, {Tustain}, {Vial}, {Walls}, {Waltham}, {Wimmer-Schweingruber}, {Woodward},
  {Young}, {de Groof}, {Pacros}, {Williams}, \& {M{\"u}ller}}]{2020SPICE}
{SPICE Consortium}, {Anderson}, M., {Appourchaux}, T., {et~al.} 2020, \bibinfo{title}{{The Solar Orbiter SPICE instrument. An extreme UV imaging spectrometer},} \aap, 642, A14, \dodoi{10.1051/0004-6361/201935574}

\bibitem[{L. {van Driel-Gesztelyi} \& L.~M. {Green}(2015){van Driel-Gesztelyi} \& {Green}}]{2015VanDriel}
{van Driel-Gesztelyi}, L., \& {Green}, L.~M. 2015, \bibinfo{title}{{Evolution of Active Regions},} Living Reviews in Solar Physics, 12, 1, \dodoi{10.1007/lrsp-2015-1}

\bibitem[{T. {Varesano} {et~al.}(2026){Varesano}, {Hassler}, {Zambrana Prado}, {Laming}, {Plowman}, {Knipp}, {Molnar}, {Barczynski}, \& {The Spice Consortium}}]{Varesano2026}
{Varesano}, T., {Hassler}, D.~M., {Zambrana Prado}, N., {et~al.} 2026, \bibinfo{title}{{First ionization potential bias evolution in an emerging active region as observed in SPICE synoptic observations},} \aap, 706, A155, \dodoi{10.1051/0004-6361/202554166}

\bibitem[{S. Wallace {et~al.}(2025)Wallace, Zambrana~Prado, Gershkovich, Viall, Young, Kucera, Lepri, Yardley, Raines, Livi, \& Dewey}]{Wallace2025}
Wallace, S., Zambrana~Prado, N., Gershkovich, I., {et~al.} 2025, \bibinfo{title}{Connecting Solar Orbiter and L1 Measurements of Mesoscale Solar Wind Structures to Their Coronal Source Using the ADAPT-WSA Model,} The Astrophysical Journal, 990, 97, \dodoi{10.3847/1538-4357/adec6c}

\bibitem[{T. {Watanabe} {et~al.}(2009){Watanabe}, {Hara}, {Yamamoto}, {Kato}, {Sakaue}, {Murakami}, {Kato}, {Nakamura}, \& {Young}}]{2009Watanabe}
{Watanabe}, T., {Hara}, H., {Yamamoto}, N., {et~al.} 2009, \bibinfo{title}{{Fe XIII Density Diagnostics in the EIS Observing Wavelengths},} \apj, 692, 1294, \dodoi{10.1088/0004-637X/692/2/1294}

\bibitem[{K.~G. {Widing}(1997){Widing}}]{1997Widing}
{Widing}, K.~G. 1997, \bibinfo{title}{{Emerging Active Regions on the Sun and the Photospheric Abundance of Neon},} \apj, 480, 400, \dodoi{10.1086/303947}

\bibitem[{K.~G. Widing \& U. Feldman(2001)Widing \& Feldman}]{widing_rate_2001}
Widing, K.~G., \& Feldman, U. 2001, \bibinfo{title}{On the {Rate} of {Abundance} {Modifications} versus {Time} in {Active} {Region} {Plasmas},} The Astrophysical Journal, 555, 426, \dodoi{10.1086/321482}

\bibitem[{P.~R. {Young}(2018){Young}}]{2018Young}
{Young}, P.~R. 2018, \bibinfo{title}{{Element Abundance Ratios in the Quiet Sun Transition Region},} The Astrophysical Journal, 855, 15, \dodoi{10.3847/1538-4357/aaab48}

\bibitem[{P.~R. Young \& H.~E. Mason(1997)Young \& Mason}]{fleck_mgne_1997}
Young, P.~R., \& Mason, H.~E. 1997, \bibinfo{title}{The {Mg}/{Ne} {Abundance} {Ratio} in a {Recently} {Emerged} {Flux} {Region} {Observed} by {CDS},} in The {First} {Results} from {SOHO}, ed. B.~Fleck \& Z.~Švestka (Dordrecht: Springer Netherlands), 523--539, \dodoi{10.1007/978-94-011-5236-5_29}

\bibitem[{P.~R. {Young} {et~al.}(2009){Young}, {Watanabe}, {Hara}, \& {Mariska}}]{2009Young}
{Young}, P.~R., {Watanabe}, T., {Hara}, H., \& {Mariska}, J.~T. 2009, \bibinfo{title}{{High-precision density measurements in the solar corona. I. Analysis methods and results for Fe XII and Fe XIII},} \aap, 495, 587, \dodoi{10.1051/0004-6361:200810143}

\bibitem[{N. {Zambrana Prado} {et~al.}(2026){Zambrana Prado}, {Kucera}, {Buchlin}, {Fazakerley}, {Reid}, \& {Pelouze}}]{2026ZP}
{Zambrana Prado}, N., {Kucera}, T., {Buchlin}, E., {et~al.} 2026, \bibinfo{title}{{First ionization potential fractionation of sulfur observed with spectral imaging of the coronal environment},} Philosophical Transactions of the Royal Society of London Series A, 384, 20250186, \dodoi{10.1098/rsta.2025.0186}

\end{thebibliography}
\bibliographystyle{aasjournalv7}



\end{document}